\documentclass[12pt]{asl}

\usepackage{graphicx}
\usepackage{xypic}
\usepackage{proofsteps}

\usepackage{graphicx}
\usepackage[dvipsnames]{xcolor}

\colorlet{listingColor}{Gray!5}
\colorlet{listingRule}{Gray!50}

\usepackage{listings}
\usepackage{setspace}

\lstdefinelanguage{PropLog}{
  morekeywords={
    spec, end,
    prop, props
  },
  literate={
    {.}{{\(\boldsymbol\cdot\)}}1
    {<=>}{{\(\Leftrightarrow\)}}3
    {/\\}{{\(\wedge\)}}2
    {\\/}{{\(\vee\)}}2
    {not}{{\(\lnot\)}}1
  }
}
\newcommand{\plspeclisting}[1][]{%
  \lstset{
    language=PropLog,
    #1
  }%
}
\lstnewenvironment{plspec}[1][]{%
  \spacing{1.2}%
  \plspeclisting[#1]%
}{%
  \endspacing
}

\lstdefinelanguage{Maude}{
  morekeywords={
    mod, endm, fmod, endfm, is,
    protecting,
    sort, sorts, subsort,
    var, vars,
    op, ops,
    eq, ceq, rl, crl,
    search
  },
  literate={
    {=>}{{\(\Rightarrow\)}}2
    {-->}{{\(\mapsto\)}}2
    {->}{{\(\rightarrow\)}}2
    {==}{{\(=\joinrel=\)}}2
    {/\\}{{\(\wedge\)}}2
    {<}{{\(\langle\)}}1
    {>}{{\(\rangle\)}}1
  }
}
\newcommand{\maudelisting}[1][]{%
  \lstset{%
    language=Maude,
    #1
  }%
}
\lstnewenvironment{maudespec}[1][]{%
  \spacing{1.2}%
  \maudelisting[#1]%
}{%
  \endspacing
}

\lstdefinelanguage{ModalLog}{
  morekeywords={
    spec, end,
    prop, props
  },
  literate={
    {forallH\ nominal}{{\(\forall\)}}1
    {.}{{\(\boldsymbol\cdot\)}}1
    {=>}{{\(\Rightarrow\)}}2
    {/\\}{{\(\wedge\)}}2
    {\\/}{{\(\vee\)}}2
    {not}{{\(\lnot\)}}1
    {<}{{\(\langle\)}}1
    {>}{{\(\rangle\)}}1
    {<=>}{{\(\Leftrightarrow\)}}3
  }
}
\newcommand{\modalspeclisting}[1][]{%
  \lstset{%
    language=ModalLog,
    #1
  }%
}
\lstnewenvironment{modalspec}[1][]{%
  \spacing{1.2}%
  \modalspeclisting[#1]%
}{%
  \endspacing
}

\makeatletter
\def\cl@chapter{\@elt {theorem}}
\makeatother

\usepackage{cleveref}

\def\PL{\mathit{P\!L}}
\def\HPL{\mathit{H\!P\!L}}

\def\FOL{\mathit{F\!O\!L}}
\def\correct{\texttt{holds}}
\def\below{\texttt{below}}
\def\above{\texttt{above}}

\def\implies{\Rightarrow}
\def\equivalent{\Leftrightarrow}
\def\Hlang{\textit{H}}

\begin{document}

\title[Computational Support for Natural Logical Reasoning]{%
  Computational Support for\\ Natural Logical Reasoning%:\\ A case study%
}

\author[R.\ Diaconescu]{R\u{a}zvan Diaconescu}
\address{Simion Stoilow Institute of Mathematics of the Romanian Academy}
\address{Research Institute of the University of Bucharest}
\email{Razvan.Diaconescu@ymail.com}

\author[I.\ \c{T}u\c{t}u]{Ionu\c{t} \c{T}u\c{t}u}
\address{Simion Stoilow Institute of Mathematics of the Romanian Academy}
\email{Ionut.Tutu@imar.ro}

\date{}


% \keywords{%
%   Logical computational modeling,
%   propositional logic,
%   modal logic,
%   algebraic specification%
% }

\begin{abstract}
  In this paper, we discuss how natural logical reasoning can be turned
  into formal reasoning that can be performed by logic-based
  computational tools.
  In our acceptation, formal reasoning need not be only
  proof-theoretic, it can be also semantic. 
  All the points we make in the paper are also supported and
  illustrated through a benchmark example. 
\end{abstract}

\maketitle

\section{Introduction}
\label{introduction}

Logical reasoning is perhaps the most distinctive feature of the human
mind. Apart from humans, no other species seem to display this capability in
a such an extensive manner.
Ideally, logical-reasoning based analysis should play the most
important role in our decision making and in our understanding of the
world.
Its latter role explains why logical reasoning has always been a central
tenet in all major philosophical traditions, from old ones such as
Buddhism and ancient Greek (in their many forms), till modern ones.

Everyday logical reasoning happens in a rather informal style.
Both the formulations and the actual reasoning resort to natural
language; we call this \emph{natural logical reasoning}.
The quest for logical formality was mainly motivated by the need to
compensate for some lack of rigour or clarity.
However, as mathematics tells us, while formal logic may perform very
well in terms of rigour,
% as in paying attention to details,
in the case of highly complex concepts and arguments (which are rather
abundant in mathematics) it may actually become a hindrance to clarity.
% understanding the bigger picture.
A chief reason for this is that completely formal arguments tend to
get very dry and huge in volume, and therefore are difficult to
communicate and enhance understanding.
That is why, contrary to what most people believe, mathematical
arguments are still essentially informal -- but this happens
without falling within the realm of natural logical reasoning;
instead, they employ techniques such as abstraction and
generalization to manage details, and rely on a rich body of
prior knowledge and background information.

The relative succes of formal logic has gradually led to the idea that
logical reasoning can be even ``mechanised''.
But the failure of Hilbert's program \cite{hilbert-program} to
``mechanise'' mathematics through formal logical reasoning showed some
of the limits of this approach.
However, this does not mean that ``mechanical'' formal logic is
useless; on the contrary, it is useful in a myriad ways.
Its usefulness is greatly enhanced by the use of computational
techniques and of computers.
Moreover, formal reasoning that is not machine assisted is impractical
due to complexity issues.
One of the important ideas put forward in this paper is to approach
natural logical reasoning through formal methods that enjoy strong
computational support.

\subsection{Three issues}

We begin the study by recognizing and discussing some important issues
that arise when travelling the path from natural logical reasoning to
computational-based mechanical formal reasoning.

The first big issue is that of formalisation.
The move from natural to formal reasoning is a highly non-trivial
enterprise.
In many situations, we still do not know how to do this; in other
situations, there can be different valid ways to do it (all of them
providing the same end result).
A good example of a case that belongs to the former category is the
Buddhist logic of N\={a}g\={a}rjuna
\cite{Stcherbatsky:Buddhist-Logic-1962,Daye:Nyaya-1977}, a
philosophical area that is receiving constant interest since many
centuries, and where some degree of formality would bring additional
support for understanding the argumentations in the line of texts
started by this philosopher and continued by his followers.
For the latter category, it suffices to consider the quiz that we
discuss below, in Section~\ref{subsection:benchmark-quiz} -- but
examples like this, and also much more complex, abound in the
formal-methods literature; see, for instance, some of the work on
checking safety properties for railway systems~\cite{RSSRail-2023}.
Anyway, this is one of the main points we want to illustrate with our
work. 

Once formalisations are established, we arrive at the second big
issue, namely how to perform formal logical reasoning.
Although mathematical logic provides a rich collection of proof
methods, it is important to understand correctly which one is the most
appropriate for a specific problem.
In most situations, when there is a choice between several ways to
perform formal logical reasoning, we need to weigh their
corresponding benefits and disadvantages, as we do in Section~\ref{section:conclusions}.
Hence, it is important to understand those aspects properly.
For instance, we have to find a good balance between proof-theoretic
and semantic reasoning.

The third issue refers to computational support.
It is not only the case that different formalisations may require
different computational tools, but even a single formalisation may be 
treated computationally in several different ways.
In this respect, we will discuss a couple of recent and powerful
computational techniques and tools that have a broad range of
applicability, well beyond the scope of the running example that we
consider in this paper.

\subsection{The benchmark quiz}
\label{subsection:benchmark-quiz}

Our discourse will happen against the background of a concrete
example.
Hereby, we hope that the points we are going to make will be more
easily understood in a way that will trigger some interest from the
side of the reader to replicate some of the techniques we are going to
present on other examples.
The source of our case study is the following logical quiz that one of
our friends found on the Facebook page of the
group \emph{Philosophy Matters}: 
\begin{quotation}
\noindent
% Which answer in this list is the correct answer to \emph{this} question?
Which of the following statements holds true?
\begin{enumerate}
\item All of the below.
\item None of the below.
\item All of the above.
\item One of the above.
\item None of the above.
\item None of the above.
\end{enumerate}
\end{quotation}
In what follows, we will explore ways to give this quiz a formal
shape, and then to solve it both mathematically, by hand, and with
computational assistance.
This journey will give us some answers to the three issues mentioned
above.
Moreover, during the journey, we will involve the semantic and the
proof-theoretic sides of logical systems, the relationship between
them, as well as some advanced computational paradigms and their
associated tools and methodologies. 
All these are rigorously based on some sophisticated mathematics such
as rewriting modulo equations or proof-by-translation techniques,
which we will not do in this paper because we aim to a wider audience.
Instead, we will provide some general explanations and give pointers
to the respective mathematical foundations.

\subsection{How the paper is structured}

The contents of the paper are as follows:
\begin{enumerate}

\item We present a classical propositional-logic approach:
  \begin{itemize}

  \item First, we discuss very briefly this logical system.

  \item Then we explain how we encode our problem in this system. 

  \item Later, we provide a semantic path to solving the problem,
    develop its computational side, and achieve its result by
    programming.

  \item Because of the small size of the problem, the semantic path
    allows also for a solution based solely on human reasoning,
    without involvement of computational tools.
    We will analyse how this compares to the machine-driven solution.

  \item We also give an alternative proof-theoretic approach.
    This approach requires some non-trivial computational
    modelling and program executions.
    In this context, we discuss the relationship between the
    model-theoretic and the proof-theoretic approaches.  

\end{itemize}

\item We present a non-classical modal-logic approach that allows
  for a formalisation that may appear closer to the original natural
  formulation of the problem:
  \begin{itemize}

  \item We start with a brief account of modal logic.

  \item Then we discuss the modal logic formalisation of the problem.

  \item Finally, we solve the problem computationally.
  %   using the
  % modal-logic-based recently developed formal specification and
  % verification language \Hlang\ \cite{IntroducingH}.
  
  \end{itemize}  

\end{enumerate}

\subsection{Prerequisites}

Our intention is to reach a wider audience than the experts in the
relevant areas of mathematics or computing science.
Therefore, we deliberately keep technicalities to a minimum.
However, some degree of knowledge about the four logical systems
involved in this paper, namely propositional logic, equational logic,
pre-ordered algebra, and modal logic, will ease the readers'
understanding of this work.
This applies also to knowledge about the two computational systems
involved, Maude \cite{maude-book} and \Hlang\ \cite{IntroducingH}.
However, as both of them are highly declarative languages and their
notation is very close to the common notations from mathematics and
logic, the meaning of the programs presented here will be effortless
to grasp.  Moreover, we will provide some supporting explanations,
which will cover both logical and computational aspects.

\section{The classical propositional-logic approach}
\label{pl-sec}

This quiz is far from being straightforward to formalise.
For the start, words such as ``all'', ``none'', ``one'' suggest a
logic with quantifiers.
Furthermore, ``above'' implies some ordering on the assertions, which
is difficult to formalise as such with classical logical systems.  Yet
another confusing factor is that the assertions seem to lack the usual
substance of the kind we may find, for example, in statements such as
``the cat is black''.
However, it is possible to overcome this even with the most common 
formal logical system: (classical) propositional logic, abbreviated
\emph{PL}.
As a general principle:
\begin{quotation}
  \noindent
When formalising a logical problem it is always good to
consider employing logical systems that are as simple as possible
and also well studied. 
\end{quotation}

\subsection{A very brief account of classical propositional logic}

\emph{PL} is the logical counterpart of \emph{Boolean algebra}
\cite{halmos63}, a kind of algebra that has many implications in
various branches of mathematics and not only -- in fact, their
development has been intertwined. 

In brief, in \emph{PL} one uses propositional variables as atomic
formul{\ae} (also called `sentences') to designate or to label
natural-language assertions. Using variables as a basis, complex
formul{\ae} are built inductively by applying the well known Boolean
connectives $\wedge$ (and), $\vee$ (or), $\neg$ (not), $\implies$
(implies), $\equivalent$~(equivalent).
As with any properly defined logical system, \emph{PL} has both
syntactic (proof-theoretic) and semantic (model-theoretic) sides.
These will be discussed and used below at appropriate moments. 

\subsection{Expressing the problem formally in propositional logic}
\label{section:PL-specification}

Employing a formal logic that is seemingly simpler than the natural
logic of a problem comes with the cost of having to perform a lower
level encoding of the problem.
This means that some aspects that are expressed naturally in the
problem get encoded as rather cumbersome formul{\ae} by using various
tricks.
In the case of our problem, we apply the following method:
\begin{itemize}

\item We label the assertions of the problem.
  The labelling enumerates the assertions by observing their order in
  the statement of the problem, so let them be \texttt{a1},
  \texttt{a2}, ..., \texttt{a6}.
  This enumeration facilitates the treatment of ``above'' and
  ``below'' in the sense of making the formul{\ae} more clear. 

\item Then, by following the original quiz, we provide definitions of
  each of the six assertions in terms of the other assertions by
  using logical equivalence and the other Boolean connectives.  

\item In each of those definitions, we have to involve explicitly all the
  necessary assertions.
  This is the cumbersome aspect of the method: ``all'', ``none'',
  ``one'' are being treated explicitly by simple exhaustive enumeration
  and by using the Boolean connectors $\wedge$, $\vee$, $\neg$.
  For our problem, this approach works pretty well because there are only
  six assertions.
  But even in this case we get some pretty large formul{\ae}.  For
  problems with significantly more assertions, the propositional
  formul{\ae} we get can be much larger, and thus harder to write,
  read, and especially to use, which is why computational modelling
  becomes essential.
  
\end{itemize}  

Here is the specification of our problem that follows the ideas just
discussed.
It is written in the propositional fragment of the Common Algebraic
Specification Language (CASL~\cite{Mosses:CASL-RM-2004}) using a
self-evident syntax that covers the common syntax of propositional
logic: \texttt{Q-PL} is the name of the specification, propositional
variables are introduced using the \texttt{props} keyword, and each of
the six assertions of the quiz is prefixed by a dot; moreover, as
mentioned already, $\wedge$ stands for conjunction, $\vee$ for
disjunction, and so on.

\begin{plspec} [%float,%
  % caption={The propositional-logic specification of the problem},%
  % label={listing:pl}%
  ]
spec Q-PL =
  props a1, a2, a3, a4, a5, a6

  . a1 <=> (a2 /\ a3 /\ a4 /\ a5 /\ a6)
  . a2 <=> not (a3 \/ a4 \/ a5 \/ a6)
  . a3 <=> a1 /\ a2
  . a4 <=> a1 \/ a2 \/ a3
  . a5 <=> not (a1 \/ a2 \/ a3 \/ a4)
  . a6 <=> not (a1 \/ a2 \/ a3 \/ a4 \/ a5)
end
\end{plspec}

\subsection{A model-theoretic solution}

The semantic way to this problem gets us to the `model theory' of
\emph{PL}.
In specification-theory terminology, the set of atomic propositions
$\{ a1, \ldots, a6 \}$ of \texttt{Q-PL} forms what we call a
\emph{PL}~\emph{signature}.\footnote{More generally, in any
  logical system, the signatures are collections of symbols that are
  structured in a way specific to that particular logic; those symbols are
  then used to build sentences, and their meaning/semantics is defined through
  interpretations in suitable mathematical structures.}
These atomic propositions are also commonly called propositional
`variables' because we can assign truth values to them.
In the common binary Boolean logic, the truth values are $0$ (meaning
`false') and $1$ (meaning `true').
Each such assignment is called a \emph{model} for the signature
$\{ a1, \ldots, a6 \}$.
So, there are $2^6 = 64$ such models.
A model $M$ for which all the assertions of \texttt{Q-PL} get
evaluated to $1$ is said to `satisfy' \texttt{Q-PL} and in the common
model-theoretic notation can be written $M \models  
\texttt{Q-PL}$. 
For instance, if $M$ is the model such that $M_{ak} = 0$ for each
$k=\overline{1,6}$, then $M$ satisfies only the first, the third, and the
fourth assertion of \texttt{Q-PL}.
The satisfaction of a sentence by a model can be computed inductively
on the structure of the sentence by using the usual Boolean algebra
operations.
For example, in the case of the second assertion, for the above model
$M$ we have the following calculation:
\[
0 \equivalent \neg (0 \lor 0 \lor 0 \lor 0) \ \ = \ \ 0 \equivalent
\neg 0 \ \ = \ \ 0 \equivalent 1 \ \ = \ \ 0
\]
which means that $M$ does \emph{not} satisfy it because we get $0$ as
a result.
Since $M$ does not satisfy all six assertions, $M$ does not satisfy
\texttt{Q-PL}.

So, in the model-theoretic approach, we have to find all models $M$
such that $M \models \texttt{Q-PL}$, and then, in each case
$k = \overline{1,6}$, to see which of $M_{ak}$ are $1$.
A  solution to the quiz is any $ak$ such that $M_{ak} =1$ for each
model $M$ that satisfies \texttt{Q-PL}.  
This is usually written $\texttt{Q-PL} \models ak$. 

This way of solving the question involves checking $M \models
\texttt{Q-PL}$ for $64$ models $M$.
From the computational side, this means to generate all $64$ models,
and then for each of them to compute the truth values of all six
assertions.
This amounts to computing $384$ truth values for \emph{PL} sentences,
which is really not easy to do by hand but quite straightforward via some
form of programming.

\subsubsection{Computing the solution by non-deterministic rewriting}
\label{section:nondet-rewrite}

Now we proceed with the programming solution, where by `programming'
we refer to a declarative kind of coding (unlike the more customary
imperative paradigm) that is deeply and rigorously based on formal
logic.
More specifically, we employ a niche form of declarative programming
that combines \emph{equational programming} -- based on equational
logic -- with \emph{non-de\-ter\-min\-is\-tic algebraic rewriting}
-- which we will explain shortly.
The former is common to the entire OBJ~\cite{iobj} family of languages,
while the latter is implemented only by two of those languages, namely
Maude \cite{maude-book} and CafeOBJ \cite{caferep}.
Here, we will use Maude.
We will solve the problem in three stages, as follows:
\begin{enumerate}

\item We will rewrite the propositional-logic specification of the
  problem, \texttt{Q-PL} from  above, in equational logic. 

\item We will write a non-deterministic rewriting program that
  generates the 64 models $M$.  
  As mentioned, this will have a declarative character, hence both the
  programming effort and the effort to read/understand it are minimal.

\item We will put together the programs thus written and execute the
  problem. 
   
\end{enumerate}

\noindent Let us spell out the details of each of the three stages just mentioned:

\begin{enumerate}

\item
The translation of \texttt{Q-PL} as an equational theory is
pretty straightforward.
We have just to consider the propositional assertions $a1, \ldots, a6$
as first-order variables of a Boolean sort, and write the \emph{PL}
sentences of \texttt{Q-PL} as Boolean terms.
Then, by conjunction, we aggregate all the six Boolean terms thus
obtained as one Boolean term.
A model $M$ is a mapping $\{ a1, \ldots, a6 \} \to \texttt{Bool}$,
where \texttt{Bool} is the set of the binary Boolean values, $\{ 0, 1
\}$, or alternatively $\{ \mathtt{false}, \mathtt{true} \}$ as is
common in programming languages (and in Maude).
We can represent conveniently such a model $M$ as a list of binary
Boolean values, such that the value at the $k$-th position in the list
means $M_{ak}$.
The equational specification \texttt{Q-EQL} written below (which, in
Maude terminology, is also referred to as a \emph{functional module},
abbreviated \texttt{fmod}) implements all these ideas:
first, the \texttt{protecting} line indicates that we import
(i.e., make available) the data type of lists of Boolean values, which
is predefined; then, we declare the six variables needed for modelling
the problem; and last but not least, we introduce an operation, called
\texttt{sat}, that establishes whether a model $M$ satisfies
\texttt{Q-PL}, meaning that the evaluation of the term encoding of
\texttt{Q-PL} gets evaluated to \texttt{true}.

\begin{maudespec}[%float,%
  % caption={The Boolean equational specification of the problem},%
  % label={listing:maude}%
  ]
fmod Q-EQL is
  protecting LIST{Bool} .
  vars a1 a2 a3 a4 a5 a6 : Bool .
  op sat : List{Bool} -> Bool .
  eq sat(a1 a2 a3 a4 a5 a6) =
    (a1 == (a2 and a3 and a4 and a5 and a6)) and
    (a2 == (not(a3 or a4 or a5 or a6))) and
    (a3 == (a1 and a2)) and
    (a4 == (a1 or a2 or a3)) and
    (a5 == (not(a1 or a2 or a3 or a4))) and
    (a6 == (not(a1 or a2 or a3 or a4 or a5))) .
endfm
\end{maudespec}

\item Now we generate the 64 models $M$.
  We have already established their representations as six-element lists of  
  Boolean values.
  The idea for generating models is very simple:
  we start with an empty list of Boolean values;
  then, at each step, we add non-deterministically one more Boolean value (i.e., either $\mathtt{false}$ or $\mathtt{true}$) to the current list;
  and we continue to do this until we get a six-elements list.
  The whole process can be represented as a binary tree, where the 64
  models are its leaves (here we use the $0$-$1$ representation of truth
  values simply for the convenience of drawing the tree). 
  \begin{equation}\label{tree}
    \xymatrix @C-5ex @R-3ex {
    & & & & \mathtt{nil} \ar[lld] \ar[rrd] & & & & \\
    & & 0 \ar[ld] \ar[rd] & & & & 1 \ar[ld] \ar[rd] & & \\
    & 00 & &  01 & & 10 & & 11 & \\
    & \ldots & &  \ldots & & \ldots & & \ldots & \\
    & 00000 \ar[ld] \ar[rd] & &  \ldots &  & \ldots & & 11111
    \ar[ld] \ar[rd] & \\    
    000000 & & 000001 & \ldots & & \ldots & 111110 & & 111111 }
  \end{equation}
  
  The Maude module \texttt{M-PL} below (which is a \emph{system
    module}, abbreviated \texttt{mod}, because it employs
  non-deterministic rewriting) builds this binary tree.
  It uses a straightforward technique that exploits the power of
  non-deterministic rewriting based on the observation that sets
  are collections of elements which are not ordered.
  To that end, we work with `configurations' \texttt{< M >}, which are
  just lists \texttt{M} of Boolean values denoting part of a model
  that is being generated.
  We surround those lists in angle brackets in order to control the
  application of the rewrite rules -- more specifically, to prevent
  arbitrary application of the rewrite rules within sublists.
  The only two rewriting rules of the program are used to build a new
  configuration from the current one by extending the list \texttt{M}
  non-deterministically with either \texttt{true} or \texttt{false}
  until we get a model -- i.e., a list of six Boolean values.
  The set \texttt{Config} of configurations obtained in this way is
  just the tree \eqref{tree}, where \texttt{< false true true true true true >}
  represents the model $011111$.
  
\begin{maudespec}[%float,%
  % caption={Generating the models},%
  % label={listing:gen}%
  mathescape=true
  ]
mod M-PL is
  protecting LIST{Bool} .
  sort Config .
  op <_> : List{Bool} -> Config .
  var M : List{Bool} .
  crl < M > => < M true > if size(M) $<$ 6 .
  crl < M > => < M false > if size(M) $<$ 6 .
endm
\end{maudespec}

The safest and simplest semantics of non-deterministic rewriting
is given by the so-called \emph{preordered algebra} (see the recent
articles on the matter, \cite{GCycles} and \cite{RewAdj}).
The semantics of \texttt{M-PL} provides such an example, the tree
\eqref{tree} representing the preorder associated to \texttt{M-PL}.
% Also, in \texttt{M-PL}, the \texttt{protecting} lines mean that we
% import (i.e. make them available) the data types of lists,
% respectively sets, of Boolean values.
\medskip

\item The execution of the Maude program, which is meant to provide the
  solution(s) to our problem, amounts to finding the models $M$ such
  that $\mathtt{sat}(M)$ holds.
  First, we have to put the two program modules, \texttt{Q-EQL} and
  \texttt{M-PL}, together by a simple use of the modularisation system
  of Maude.
  Then, we launch a \texttt{search} command that is actually building
  the tree of configurations, as represented in \eqref{tree}, and while
  doing so, it checks which of those configurations correspond to models
  $M$ such that $\mathtt{sat}(M)$ holds.
  That is, through \texttt{search}, the program looks for all lists of
  Boolean values that have exactly six elements and satisfy the equations
  corresponding to \texttt{Q-PL}. 
  
\begin{maudespec}[%float,%
  % caption={Executing the problem},%
  % label={listing:exec}%
  ]
mod M-Q-EQL is
  protecting M-PL + Q-EQL .
  var M : List{Bool} .
endm

search in M-Q-EQL : < nil > =>* < M > such that sat(M) .
\end{maudespec}

The answer of the system is (in abbreviated form):
\begin{maudespec}[%float,%
  % caption={The answer},%
  % label={listing:exec}%
  ]
Solution 1 
M --> false false false false true false

No more solutions.
\end{maudespec}
This is easy to read and understand: only one model $M$
satisfying the equational translation of \texttt{Q-PL} is
found, and in this model only $a5$ has the value \texttt{true}.
This allows us to answer the original question, in the same style as 
its formulation, as follows:

\

\begin{quotation}
\fbox{Only the statement 5 holds true.}
\end{quotation}

\

To summarise, we get only one model for our quiz, and in that
model there was only one \texttt{true} value, the interpretation of
the fifth variable. 

\end{enumerate}

\subsubsection{Building models `by hand'}
\label{section:models-by-hand}

When the problem was proposed, we think the authors did not envisage a
solution of the kind we developed above.
Being proposed in a philosophy forum, we can guess that their
intention was to make the main audience think of a natural-reasoning solution.
However, for more mathematically oriented minds, the fist attempt would likely be to model the problem rigorously in some framework of choice, such as mathematical logic,
and then to solve it therein.
For solving it, it is not reasonable to expect to do by hand exactly
what we just did by programming -- brute force can sometimes be an
effective way to solve problems, but here we \emph{have} to act
smarter. 

So, we have to traverse the path from the root of \eqref{tree} to the
model that satisfies \texttt{Q-PL}.
Let us forget what we already know, that there exists exactly one such
a model, and do things from a fresh perspective.
The main idea is to `cut' branches of the tree that cannot lead to a
model of \texttt{Q-PL}.
The main problem is that the order $a1, a2, \ldots, a6$, which is
underlying the programming solution above, may not be the best one for
what we want to do now. 
An appropriate order to proceed is quite crucial for reaching an
optimal complexity, but how to establish it is a difficult matter.
It is very much a matter of insight, of an in-depth intuition on the
inter-dependencies between the six sentences of
\texttt{Q-PL}.
Let us call those sentences by $\rho_1, \rho_2, \ldots, \rho_6$, in
the order they appear in the specification.
For instance, $\rho_3$ stands for $a3 \Leftrightarrow a1 \land a2$. 

Let us start from $a4$ and perform some case analysis:
\begin{itemize}

\item If $M_{a4} = 1$ then we successively obtain that
  $M_{a2} = M_{a5} = M_{a6} = 0$ (from $\rho_2$, $\rho_5$, $\rho_6$),
  hence $M_{a1} = M_{a3} = 0$ (from $\rho_1$, $\rho_3$).
  Apparently we are done, but let us get back to $\rho_4$.
  With these values, $M \not\models \rho_4$!
  So, $M_{a4} = 1$ does not work.
  Nonetheless, we have learned something important: when building
  models by analysing the sentences of \texttt{Q-PL}, at the very end,
  we have to check that the inferred assignment of Boolean values to
  variables is indeed a model of the specification.

\item The other case is $M_{a4} = 0$.
  Then $M_{a1} = M_{a2} = M_{a3} = 0$ (from $\rho_1$, $\rho_2$,
  $\rho_3$).
  It successively follows that $M_{a5} = 1$ (from $\rho_5$) and that
  $M_{a6} = 0$ (from $\rho_6$).
  We check whether $M \models \texttt{Q-PL}$, and notice that it does. 
  
\end{itemize}
From this reasoning, we can see that $M$ is unique in the sense that
there is only one acceptable value for $M_{a4}$, and that value
determines the valuations of all the other five variables.
Moreover, we have arrived at the the same result as we previously did
by programming.

Note that this choice -- i.e., to start with $a4$ -- worked nicely
because we had only one case splitting, at the beginning.
For the remaining variables, there was a deterministic process of
establishing appropriate truth values.
We encourage readers to try to replicate the outcome by starting the
analysis from another variable to see the advantage of our choice for $a4$.
Also, this helps us understand that while the programming solution would work
well also for much bigger problems, this would not be the case for
`by-hand' solutions. 

\subsection{A proof-theoretic solution}

Now, we pretend (again) that we do not know anything about the
solution to the quiz that we have developed above, and we do it in
a completely different way.
The only thing we inherit from the previous approach is the $\PL$
formulation of the quiz.
So, we continue to stay within $\PL$. 

\subsubsection{On the proof-theoretic approach, in general}

The semantic approach worked nicely for our benchmark problem, but
that was because both the set of the models and the models themselves
were finite.
Computational methods also rely on finiteness. 
But finiteness is rare.
For instance, in first-order logic, the models are in general
infinite and also the number of models for a given signature is
infinite, even if the signature is finite.
And this happens in most logical systems.
That is the point of proof theory in general, to have a finitary proof 
procedure even if the model theory has a an infinitary nature.
The aim of any proof theory is to establish consequence relations that
explain if/how some logical sentence `follows' from other logical sentences.
Let us have a look at our quiz from this perspective.

If we can get that $\texttt{Q-PL} \models ak$, for some
$k = \overline{1,6}$, read as ``$ak$ is a \emph{semantic
  consequence} of \texttt{Q-PL}'', then we can say that $ak$ holds
true.
Note that now $\models$ is used in two different ways that are
  related as follows: for any model $M$ of \texttt{Q-PL}, which means that
$M \models \texttt{Q-PL}$, we have $M \models ak$.
In a more informal wording, $ak$ is true in any situation that
validates the statements of the quiz.
Note that, since we forgot the result obtained with the previous
approach, there can be several `correct' ($ak$)s, none, one, or many.  

To establish a semantic consequence $E \models \rho$ between a set $E$ of sentences
and some sentence $\rho$ can be (and in general it really is, in the straightforward
approach) an infinitary procedure because we have to consider all possible
models, select those that satisfy $E$, and then check that all of them satisfy $\rho$ too.  
What proof theory does is that it replaces the semantic consequence
relation $\models$ by another `consequence' relation $\vdash$ that does not directly involve
models, but only sentences, and can be established by finite procedures.
This is one of the central topics in logic, and it is a difficult
one for several reasons.
For instance, $\vdash$ needs to emulate the semantic consequence
$\models$.
This has two aspects.
On the one hand, we need that $\vdash \ \subseteq \ \models$, in other 
words what we establish as consequence should also be a valid model-theoretic consequence.
This is the only kind of validation that makes sense, and in logic is
known as \emph{soundness}.
On the other hand, it is highly desirable to be able to prove whatever
is `true', meaning $\models \ \subseteq \ \vdash$.
This is called \emph{completeness}. 

\subsubsection{The proof theory of $\PL$}

A good way to defining proof-theoretic consequence relations is as follows:
\begin{itemize}

\item define `atomic' proofs, called `proof rules'; and then

\item define a way to compose proofs, such that any possible
  consequence can be obtained from proof rules by such
  compositions.
  
\end{itemize}
The composition of proofs/consequences can be defined at a general
level, independently of the logical system of choice.
According to \cite{iimt}, the following meta-rules define the
compositions of consequences (in the enumeration below, $E$, $E'$, and $E''$
stand for finite sets of sentences): 
\begin{proofsteps}[leftmargin=1em, justwidth=5em, stepsep=-1pt,
  justformat=\footnotesize\raggedleft] 
  \step*{}{$E \vdash E$}{\emph{reflexivity}}
  \step*{}{$E \vdash E''$ when $E \supseteq E'$ and $E' \vdash E''$}{\emph{monotonicity}}
  \step*{}{$E \vdash E' \cup E''$ when $E \vdash E'$ and $E \vdash
    E''$}{\emph{union}} 
  \step*{}{$E \vdash E''$ when $E \vdash E'$ and $E' \vdash
    E''$}{\emph{transitivity}.}
\end{proofsteps}
Then, for any particular logical system one has to come up with a
system of proof rules.
$\PL$ has many systems of proof rules, all of which determine, in the
end, the same proof-theoretic consequence relation that enjoys soundness
and completeness.
Here is a famous one by the Polish logician Jan {\L}ukasiewicz
(the symbols $p$, $q$, $r$ are meta-variables that stand for any
propositional sentence):
\[
  \begin{array}{ll}\hspace{-10em}
(P1) &\emptyset \ \vdash \ p \implies (q\implies p) \\\hspace{-10em}
(P2) &\emptyset \ \vdash \ (p \implies (q \implies r)) \implies
    ((p \implies q) \implies (p \implies r))\\\hspace{-10em}
(P3) &\emptyset \ \vdash \ (\neg p \implies \neg q) \implies (q
    \implies p) \\\hspace{-10em}
(MP) &\{ p, p \implies q \} \ \vdash \ q \\
  \end{array}
\]
The soundness of the proof/consequence system thus determined is
straightforward to establish (it can be a simple exercise for most of
the readers); however, for completeness there is an entirely
different, but well-known, story. Most mathematical logic textbooks
(e.g. \cite{chang-keisler}, etc.) deal with the completeness of $\PL$,
though not exactly for the system of rules provided above.

\subsubsection{Formal proofs in $\PL$ by rewriting}
\label{subsection:formal-proofs-by-rewriting}

Now, there is a strong temptation to use the proof system for $\PL$
presented above and try to establish $\texttt{Q-PL} \vdash ak$, for $k
= \overline{1,6}$.
But this idea would lead to a terrible nightmare for a couple of reasons:
\begin{itemize}

\item   
We can start combining the proof rules by using meta-rules
to produce new consequences.
A lot of them, and at the crossroads of this process we will not
know which way to go, because this will look like a huge, infinite proof tree
where our proof goal will possibly be found at a leaf. 
We can perform a breadth-first traversal of the tree, but the
complexity of that would easily exceed even
high-performance computing systems.

\item 
Another issue is that, when $E \vdash \rho$ does not actually hold, which we
cannot know beforehand, the search for a proof for it might go on
forever. And checking $E \vdash \lnot \rho$ at the same time does
not help much, because the two relationships are not contradictory
opposite (both may be false).
Therefore,  we have no clue about how much to wait to get a result
from running the computing system that checks the entailment.

\end{itemize}
Neither of these issue is necessarily specific to $\PL$; they are
common to all logical systems.
However, $\PL$ is a very lucky case, because there is a way to
establish $E \vdash \rho$ that is computationally viable and convenient, in
contrast with the straightforward proof procedure described above.
This goes as follows:
\begin{itemize}

\item We get a complete system of proof rules for $\PL$ that, when
  interpreted as a rewriting system, is \emph{confluent} and
  \emph{terminating}. 
  This means that we can do the proofs by rewriting in a
  deterministic/linear way, which also means it is very efficient. 
  No crossroads, no non-determinism.
  Moreover, there is a guarantee that it always terminates, thus
  providing us with a \emph{decision procedure} for $\PL$.
  This rewriting system of proof rules that we are using here
  was discovered by Hsiang and reported in \cite{hsiang81}, and
  has become a basis for automated verification of hardware circuits
  \cite{goguen89,funnel92}, etc.

\item Then a consequence $E \vdash \rho$ is encoded as the $\PL$
  sentence $\bigwedge E \implies \rho$, where $\bigwedge E$ means the
  conjunction of all the sentences in $E$. 

\item We feed $\land E \implies \rho$ to the rewriting system and let it
  yield a result.
  If that result is \texttt{true}, then $E \vdash \rho$ holds; otherwise,
  it does not hold. 
  
\end{itemize}

\subsubsection{Actually solving our quiz}
\label{section:solving-the-quiz}

The built-in module \texttt{BOOL} in the Maude system implements the
decision procedure for $\PL$ discussed above.
A detailed presentation of the module can be found
in~\cite[Chapter 9]{maude-book}.
Here, let us only mention a couple of interesting aspects about the
rewrite system of \texttt{BOOL}.
\begin{itemize}

\item It is essentially based on the constants \texttt{true} and
  \texttt{false}, and on two binary Boolean connectives, which in
  Maude are of course encoded as operations: \texttt{and} and
  \texttt{xor} (exclusive or).
  (Incidentally, Boolean circuits are also constructed only from
  \texttt{and} and \texttt{xor} gates.)
  The other Boolean connectives/operations do exist as well, but
  they are defined subsequently in terms of the former operations.
  So, the evaluation of a propositional sentence (aka Boolean
  term) has two stages: first it gets expressed as a term formed
  only with \texttt{and} and \texttt{xor} as non-constant operations,
  and then this is further evaluated to a \emph{normal form}.
  A normal form is a term that cannot be rewritten anymore, and thus
  the end of a computation by rewriting.

\item The rewriting system is not an ordinary term rewriting system,
  but a term rewriting system \emph{modulo equations}.
  Except for the implication, all binary operations are specified from the
  start as being commutative and associative, which means that we don't
  weally rewrite terms, but \emph{equivalence classes} of terms as 
  determined by the commutativity and the associativity equations --
  see, e.g., the survey~\cite{Dershowitz-Jouannaud:Rewrite-Systems-1990}.
  There are important reasons to do this that go beyond the scope of
  our paper; still, let us just mention that this approach involves
  some very sophisticated implementation technologies. 
  
\end{itemize}
Within the following module \texttt{Q-PROPC}, we just encode the
assertions of the quiz as a single Boolean term.
The imported module \texttt{PROPC}, which we do not list, merely adds
the logical equivalence $\equivalent$ as a Boolean operation
\texttt{iff} (together with its definition in terms of \texttt{xor}),
as the built-in module \texttt{BOOL} lacks it.
The Boolean term defining the quiz is essentially the one from
\texttt{Q-EQL} (from \Cref{section:nondet-rewrite}), but with
$=$ replaced by \texttt{iff}, because in this setting we cannot
emulate logical equivalence by equality.
Also, while in \texttt{Q-EQL}, $a1, \dots, a6$ were variables, in
\texttt{Q-PROPC} below they are constants, so they are part of the
signature.
In other words, in \texttt{Q-EQL} these have a semantic role, while in
\texttt{Q-PROPC} they are symbolic entities playing a syntactic role. 
\begin{maudespec}[%float,%
  % caption={The quiz as Boolean term},%
  % label={listing:propc}%
  ]
fmod Q-PROPC is
  extending PROPC .
  ops a1 a2 a3 a4 a5 a6 q-term : -> Bool .
  eq q-term =
    (a1 iff (a2 and a3 and a4 and a5 and a6)) and
    (a2 iff (not(a3 or a4 or a5 or a6))) and
    (a3 iff (a1 and a2)) and
    (a4 iff (a1 or a2 or a3)) and
    (a5 iff (not(a1 or a2 or a3 or a4))) and
    (a6 iff (not(a1 or a2 or a3 or a4 or a5))) .
endfm
\end{maudespec}
Readers with a higher degree of fluency in algebraic specification may
notice the use of `extending' rather than `protecting' when importing
\texttt{PROPC}. The explanation is as follows:
The semantics of \texttt{PROPC} is the binary Boolean model (and its
\emph{isomorphic} copies\footnote{Copies that are obtained by one-to-one
  renamings of the elements of the model.}), so its has only two
elements; we may consider them as $0$ and $1$ -- this is related to
the fact that each term of \texttt{PROPC} gets evaluated to either
\texttt{true} or \texttt{false}. 
The module \texttt{Q-PROPC} adds six new constants, leading to many
more other normal forms, besides \texttt{true} and \texttt{false}.
For instance, a term $\bigwedge E \implies \rho$ that corresponds to a
consequence $E \vdash \rho$ that is not valid does not evaluate to
\texttt{true} and in most cases does not evaluate \texttt{false} either.
This means that the model of \texttt{Q-PROPC} (there are also
isomorphic copies to that, but let us ignore this trivial aspect) adds
new elements to the model of \texttt{PROPC} without collapsing the two
existing elements of that model.

Let us now use \texttt{Q-PROPC} to obtain the solution to our quiz.
For this, we run a series of commands in Maude that are meant to
reduce/evaluate given terms to their corresponding normal forms:
\begin{maudespec}
  red in Q-PROPC : q-term implies a1 .
  red in Q-PROPC : q-term implies a2 .
  red in Q-PROPC : q-term implies a3 .
  red in Q-PROPC : q-term implies a4 .
  red in Q-PROPC : q-term implies a5 .
  red in Q-PROPC : q-term implies a6 .
\end{maudespec}
Only in the case of the fifth evaluation we get \texttt{true} as
result.
According to the discussion on the proof-theoretic approach to our
quiz, that is enough to conclude that only $a5$ `holds true'.

However, we can do some more investigations by trying also:
\begin{maudespec}
  red in Q-PROPC : q-term implies not(a1) .
  red in Q-PROPC : q-term implies not(a2) .
  red in Q-PROPC : q-term implies not(a3) .
  red in Q-PROPC : q-term implies not(a4) .
  red in Q-PROPC : q-term implies not(a6) .
\end{maudespec}
For each of these five evaluations we get the result \texttt{true},
which means that in all models $M$ of \texttt{Q-PL},
$M_{a1} = M_{a2} = M_{a3} = M_{a4} = M_{a6} = 0$ and $M_{a5} = 1$.
This simply means that \texttt{Q-PL} has only one model.
Now, let us forget that we forgot about the model-theoretic solution to
the quiz, and note that both approaches produced exactly the same
results.

To conclude this section, let us also note a few other
interesting aspects:
\begin{itemize}

\item In the proof-theoretic approach, once we understood what should
  be done, the programming from our side was completely trivial.
  However, this happened against the background of a very powerful
  rewriting technology, including rewriting modulo equations and a
  decision procedure for $\PL$. 
  
\item Even though the 11 evaluations above took almost no time to
  compute, they still involved about 4000 rewrite steps each.
  This corresponds to the number of formal proof steps involved in
  establishing the respective $\PL$ consequences by using directly
  $\PL$ proof systems.
  This kind of complexity is too high for doing such proofs by hand,
  without tool support.
  
\end{itemize}

\section{The non-classical modal-logic approach}

So far, we did not deal directly with adpositions such as
``below'' and ``above'', nor with quantifiers such as ``all'',
``none'', and ``one'', because classical
propositional logic lacks the expressivity needed for that purpose. 
Instead, we have encoded them explicitly in the formul\ae\ that we
wrote based on the natural ordering of the six statements of the
problem. 
From a propositional-logic perspective, the fact that \(a{2}, \dotsc,
a{6}\) are all the assertions below \(a{1}\) was not part of the
formalisations; to counterbalance the missing 
information, we have explicitly expressed that \(a{1}\) holds true
when (and only when!) the assertions \(a{2}, \dotsc, a{6}\) hold
true.  
Therefore, there was a significant representational effort, which may
have some shortcomings due to the low-level character of the
representations.
For instance, if we had something like twenty assertions instead of
just six, the sizes of \texttt{Q-EQL} and \texttt{Q-PL} would already
explode quite badly due to the explicit specification of the
dependence of each assertion on the rest.
And a larger size also means an increased risk of introducing errors.
For fully understanding this issue it is worth inventing a similar
problem with more assertions than six. 
We recommend readers to try this. 

In this section, we approach our quiz using a more expressive logic
in which the relationships ``below'' and ``above'' are encoded in a
more faithful manner.   

% So far, we have deliberately avoided dealing with adpositions such as
% ``below'' and ``above'', or with quantifiers such as ``all'',
% ``none'', and ``one'' at the formal level -- because classical
% propositional logic lacks the expressivity needed for that purpose. 
% Instead, we have encoded them explicitly in the formul\ae\ that we
% wrote based on the natural ordering of the six statements of the
% problem. 
% To give an example, from a propositional-logic perspective, the fact
% that \(a_{2}, \dotsc, a_{6}\) are all the assertions below \(a_{1}\)
% is not part of the formalisations considered up to this point; to
% counterbalance the missing information, we have explicitly expressed
% that \(a_{1}\) holds true when (and only when!) the assertions
% \(a_{2}, \dotsc, a_{6}\) hold true. 
% Therefore, there is a significant informal, and prone to error, step
% in the propositional-logic representation of the problem. 
% This shortcoming can be addressed by moving to a different, more
% expressive logic that can faithfully encode relationships such as
% ``below'' and ``above''.

\subsection{Employing modal logic}

The new logic we are going to use now is called \emph{propositional
hybrid logic}~\cite{Brauner:Hybrid-logic-and-its-Proof-Theory-2011}
(abbreviated $\HPL$), which belongs to the wider family
of \emph{modal logics}~\cite{Blackburn-deRijke-Venema:Modal-Logic-2001}.
All modal logics are logics in the same sense as $\PL$ is a logic,
which means that they have sentences, models, a satisfaction relation
between models and sentences (also denoted $\models$), and a proof
theory.
The difference between $\HPL$ and $\PL$ is that the former, being more
expressive than the latter, is a bit more complicated in all its
components.

\subsubsection{How this works -- the semantics}
\label{section:HPL-semantics}

Instead of considering the six propositional variables $a1, \ldots,
a6$ like in Section \ref{pl-sec} we consider only one, say
\(\correct\), but which exists independently in six `places',
say $s_1, \ldots, s_6$.
For instance, $a3$ from the $\PL$ approach to the problem corresponds
now to the assertion ``\(\correct\) at $s_3$''.
It is not wrong to think of six propositional-logic models, one at
each of the six `places' $s_1, \ldots, s_6$; they are all models of
the same propositional-logic signature, \(\{\correct\}\), so each of
them gives its own valuation of the variable \(\correct\).
Then, involving ``below'' means that we consider the binary relation $\{
(s_i, s_j) \mid i < j \}$, and for ``above'' its inverse.
These two relations on the six `places' constitute what modal
logicians call a \emph{Kripke frame} for our problem.
In modal-logic jargon, the `places' $s_1, \ldots, s_6$ are called
\emph{possible worlds}. 
When we assign a Boolean value ($0$ or $1$) to the variable \(\correct\) at
each possible world $s_i$, for $i = \overline{1,6}$, we obtain a \emph{Kripke
  model}.
Here is how we may depict a possible Kripke model for our quiz:

\bigskip\noindent\begin{minipage}{.5\linewidth}
\[
  \xymatrix @R=1ex @C=0pt {
    {} & *++[F--]{s_{1}\colon \correct \mapsto 0} & {}
    \ar @/^/ [d]
    \ar @/^1pc/ [dd]
    \ar @/^1.5pc/ [ddd]
    \ar @/^2pc/ [dddd]
    \ar @/^2.5pc/ [ddddd]
    \\
    {}
    \ar @/^/ [u]
    & *++[F--]{s_{2}\colon \correct \mapsto 0} & {}
    \ar @/^/ [d]
    \ar @/^1pc/ [dd]
    \ar @/^1.5pc/ [ddd]
    \ar @/^2pc/ [dddd]
    \\
    {}
    \ar @/^/ [u]
    \ar @/^1pc/ [uu]
    & *++[F--]{s_{3}\colon \correct \mapsto 0} & {}
    \ar @/^/ [d]
    \ar @/^1pc/ [dd]
    \ar @/^1.5pc/ [ddd]
    \\
    {}
    \ar @/^/ [u]
    \ar @/^1pc/ [uu]
    \ar @/^1.5pc/ [uuu]
    & *++[F--]{s_{4}\colon \correct \mapsto 0} & {}
    \ar @/^/ [d]
    \ar @/^1pc/ [dd]
    \\
    {}
    \ar @/^/ [u]
    \ar @/^1pc/ [uu]
    \ar @/^1.5pc/ [uuu]
    \ar @/^2pc/ [uuuu]
    & *++[F--]{s_{5}\colon \correct \mapsto 1} & {}
    \ar @/^/ [d]
    \\
    {}
    \ar @/^/ [u]
    \ar @/^1pc/ [uu]
    \ar @/^1.5pc/ [uuu]
    \ar @/^2pc/ [uuuu]
    \ar @/^2.5pc/ [uuuuu]
    & *++[F--]{s_{6}\colon \correct \mapsto 0} & {}
  }
\]
\end{minipage}\hfill\begin{minipage}{.46\linewidth}
  \footnotesize
  In this graphical representation, each possible world
  and the propositional assignment associated to it is framed using a
  dashed line.\\  

  \
  
    The two relations of the underlying Kripke frame are depicted
    using arrows: those on the left correspond to \textit{above},
    while those on the right correspond to \textit{below}. 
  \end{minipage}

  \

  \

Like in the $\PL$ approach, the issue is to find the (Kripke) models
that \emph{satisfy} the constraints of our problem.

\subsubsection{Modalities}

In this way, we arrive at the issue of expressing/specifying the
  semantics (i.e., Kripke models) in an appropriate formal
  language.\footnote{However, this is not how things have been done
    historically. 
  With modal logic, the language was developed first, and then, much
  later, Saul Kripke came up with a precise mathematical meaning or
  interpretation for the modal language (see~\cite{Kripke:Semantical-Considerations-on-Modal-Logic-1963,vanBenthem:Rolling-Down-the-River-2012}).}
For that purpose, we need to complicate a bit the concept of $\PL$
sentence in order to cope with the relations ``below'' and ``above''
in the Kripke models.
The formal language is achieved by considering new sentence
constructs, in addition to those provided by $\PL$ ($\land$, $\lor$,
$\neg$, etc.), that are called \emph{modalities}.
Those are meant to express the possibility or the necessity to
access possible worlds through the frame relations.
Thus, for ``below'' we have two modalities: ``necessarily below'',
written  $[\below]$, and ``possibly below'', written $\langle\below\rangle$.
Then, given a Kripke model $M$ and a sentence $\rho$, we say that
``$M$ satisfies $[\below]\rho$ at $s_i$'' when $M$
satisfies $\rho$ at any \emph{any} $s_j$ that is ``below'' $s_i$.
By considering ``below'' as a relation (as we discussed above),
in mathematical language this can be written as follows: 
\[
  M \models^{s_i} [\below] \rho \mbox{ \ when for any}
  \ s_j \ \mbox{such that} \ (s_i, s_j) \in \textit{below}\ \ 
  \mbox{we have}\ M \models^{s_j} \rho.
\]

Besides modalities, $\HPL$ also provides a \emph{local-satisfaction
  operator}, denoted \(@\), that allows us to refer to certain
possible world within sentences.
Using that operator, $M \models^{s_i} [\below] \rho$ can also be written as
$M \models @ s_i [\below] \rho$.
The latter formulation has the advantage of making the possible world
\(s_{i}\) where \([\below] \rho\) is evaluated explicit within the
sentence \(@ s_i [\below] \rho\).  We will use this feature extensively
in the following formalisation of the quiz.

% \[
% M \models @ s_i [\below] \rho \mbox{ \ if and only if for each}
%   \ s_j \ \mbox{such that} \ (s_i, s_j) \in \textit{below}, \ 
%   M \models @ s_j \rho.
% \]

It is worth noting that, for sentences of the form \(@ s_{i} \rho\),
if $\rho$ does not contain any modality, then satisfaction at $s_i$ is
just ordinary $\PL$ satisfaction of $\rho$ at $s_i$ (recall that at
each $s_i$ we have a $\PL$ model, which we may denote by $M^{s_i}$).
In mathematical language, this means that $M \models @ {s_i} \rho$ if and
only if $M^{s_i} \models \rho$.
Moreover, when $M^{s_i} \models \rho$ for each possible world $s_i$ we
write $M \models \rho$. 

For the satisfaction of $\langle \below \rangle \rho$ we just
replace ``any'' by ``some'' in the definition of the satisfaction relation;
and for sentences of the form $[\above] \rho$ or $\langle \above \rangle \rho$ we simply
consider the relation \textit{above} instead of \textit{below}.
In this way, we can express the constraints of our problem without
having to repeat explicitly six times what ``below'' and ``above'' mean.
It is enough to do that only once when specifying the Kripke frames.

\subsection{A formal specification in modal logic}
\label{subsection:formal-specification-in-HPL}

Based on the above ideas, the following is an $\HPL$ specification of
the Kripke models of our problem:

\begin{modalspec}[mathescape=true]
spec Q-ML =
  prop holds
  nominals s1, s2, s3, s4, s5, s6
  modalities above, below

  . s1 \/ s2 \/ s3 \/ s4 \/ s5 \/ s6
  . @ s$i$ : <below> s$(i+1)$ $\quad \textrm{for each index}\ 1 \leq i < 6$
  . forallH nominal s . @ s : not <below> s
  . forallH nominal s . (<below> <below> s) => <below> s
  . forallH nominal s . forallH nominal t . (@ s : <above> t) <=> (@ t : <below> s)

  . @ s1 : holds <=> [below] holds
  . @ s2 : holds <=> [below] not holds
  . @ s3 : holds <=> [above] holds
  . @ s4 : holds <=> <above> holds
  . @ s5 : holds <=> [above] not holds
  . @ s6 : holds <=> [above] not holds
end
\end{modalspec}
This specification has three distinct parts, that we are going to
discuss now:
\begin{enumerate}

\item The first part defines the syntactic stuff, the propositional
  variables (only one in this case), the designations for the possible
  worlds of Kripke models (called \emph{nominals} in $\HPL$ jargon),
  and the modalities.

\item The second part specifies the Kripke frame.
  It is a \emph{categorical} specification because
  there is essentially only one Kripke frame that satisfies these
  constraints,\footnote{In precise mathematical terminology, this
    translates to all Kripke frames being
    \emph{isomorphic}. Informally, this means that they differ only by
    different designations of their entities.} and that is the
  intended Kripke frame of the quiz.
  \begin{itemize}

  \item The first constraint specifies that the frame does not have
    any other possible worlds besides $s_1, \ldots, s_6$.
    The way it is written exploits the fact that nominals
    can also act as hybrid-logic sentences.
    Such sentences are satisfied only at the possible worlds that they
    designate; that is, the satisfaction of a nominal sentence $s$ by
    a Kripke model $M$ is defined by $M \models^t s$ if and only if $s = t$,
    for any possible world \(t\).

  \item The second, third, and fourth constraints ensure that
    \textit{below} is the intended relation $\{ (s_i, s_j) \mid 1 \leq i < j \leq 6\}$.
    Note an important feature of $\HPL$, namely the possibility to
    quantify over nominals. 

  \item The last constraint is nothing but a way of saying that the
    relation \textit{above} is precisely the inverse, or transpose,
    of \textit{below}.

  \end{itemize}
  
\item The third and final part of the specification uses modalities
  to formulate the six constraints of our problem.
  This comes as close as possible to the natural-language
  presentation of the problem.
  At the end, from all Kripke models that can be defined (by
  independently assigning Boolean values to the variable \correct\ at
  each possible world) on top of the specified Kripke frame that we
  discussed above, we will get only one model that satisfies this
  final segment of the specification.
  That model is precisely the one depicted in \Cref{section:HPL-semantics}.
  How this happens, we will see below.
  
\end{enumerate}

\subsection{Computing the solution with \Hlang}

To solve the problem computationally, in its $\HPL$ formalisation, we
employ \Hlang~\cite{IntroducingH}, modern and highly expressive formal
specification and verification language for hybrid logics. 
Its first implementation has been built on top of the Heterogeneous
Tool Set (Hets)~\cite{Mossakowski-Maeder-Luttich:Hets-2007}; this work
been reported in ~\cite{Codescu:H-2019}.  
\Hlang\ realizes a verification method that belongs to a
model-theoretic paradigm known as \emph{logic by translation}.
The logical foundations of \Hlang\ have been developed in~\cite{EncHybrid}.
% and~\cite{Cerioli-Meseguer:May-I-borrow-your-logic-1997} for a more
% general seminal work on this topic. 

In essence, doing logic by translation refers to importing results
about a logic -- or about mathematical objects such as specifications
within the realm of that logic -- from another logic that is perhaps
more developed, or which enjoys better tool support.  
In order to do so, the two logics need to be linked through an
appropriate kind of mapping that allows concepts and results to be
transported from one logic to the other, and back.
Such a mapping should have both a syntactic and a semantic component,
which would be used to translate sentences and models, respectively,
between the two logics.
For \Hlang, that mapping is rooted in the traditional translation of
modal-logic into first-order logic ($\FOL$) \cite{bentham88}.
To illustrate the formal verification process, suppose we want to
prove that the statement \(s_{k}\) holds true, for some index \(k\).  
This amounts to checking that the sentence \(@{s_{k}}\colon \correct\) is a
\emph{semantic consequence} of \texttt{Q-ML}; or, in symbols,
\(\texttt{Q-ML} \models @{s_{k}}\colon \correct\). 
We proceed as follows:
\begin{itemize}

\item First, both the specification \texttt{Q-ML} and the property
  $@{s_{k}}\colon \correct$ that we want to check get translated into
  $\FOL$, resulting into a new $\FOL$ specification, which we denote
  \((\texttt{Q-ML})_{\FOL}\), and a $\FOL$ sentence
  \((@{s_{k}}\colon \correct)_{\FOL}\); the translation from modal
  logic to $\FOL$ essentially encodes modalities using quantifiers:
  ``possibly'' using ``exists'', and ``necessarily'' using
  ``forall''.
  
\item Then, the consequence
  \( (\texttt{Q-ML})_{\FOL}\models (@{s_{k}}\colon
  \correct)_{\FOL} \) gets solved by resorting to tools that are
  specific to $\FOL$ (which are many!).

\item Lastly, based on the answer obtained at the previous step, we
  draw a conclusion concerning the original $\HPL$ consequence. 

\end{itemize}

The former two steps are preformed by the machine, and require some
computational effort, whereas the latter step is immediate and comes
with the mathematical theory of the translation of modal logic into
first-order logic.
It makes use of an essential model-theoretic property of the
translation known as \emph{conservativity}, which means that semantic
consequence is not only preserved when moving from $\HPL$ to $\FOL$,
but also reflected.  
That is,
\[
\texttt{Q-ML} \models @{s_{k}}\colon \correct
\mbox{ \ if and only if \ }
(\texttt{Q-ML})_{\FOL} \models (@{s_{k}}\colon
\correct)_{\FOL}.
\]
The \Hlang\ tool automates the proof-by-translation procedure outlined
above and enables us to resort to state-of-the-art $\FOL$ theorem
provers.
Computations with these provers are then based on proof theory.
However, this method has a crucial semantic side which has to do with
the semantic consequence and with the way this is preserved and
reflected along the translation. 

\subsubsection{Actually doing it}

Thus, we have to check for which $k = \overline{1,6}$ we have
\(\texttt{Q-ML} \models @{s_{k}}\colon \correct\).
This task can be presented to \Hlang, so that it can be solved, as follows:
\begin{modalspec}
spec Q-ML-CK =
  Q-ML
then %implies
  . @ s1 : holds
  . @ s2 : holds
  . @ s3 : holds
  . @ s4 : holds
  . @ s5 : holds
  . @ s6 : holds
end
\end{modalspec}

As we discussed, the actual verification is not carried out by \Hlang\
directly; instead, we use $\FOL$ theorem provers that are
integrated with the Heterogeneous Tool Set (Hets), on top of which
\Hlang\ is running.
Vampire~\cite{Riazanov-Voronkov:Vampire-2002},
SPASS~\cite{Weidenbach-Dimova-Fietzke-Kumar-Suda-Wischnewski:SPASS-3.5-2009},
and E~\cite{Schulz-Cruanes-Vukmirovic:E-2.3-2019}
are three notable examples.
The results that these provers provide are essentially the same,
meaning that the proofs are obtained (when possible!) in a fraction of
a second -- but they typically consist of a couple thousand inference
steps, so these proofs cannot really be replicated by hand.

Similarly to the first experiment conducted in
\Cref{section:solving-the-quiz}, we notice that only the fifth
property is proved and that none of the other five properties are
proved.
The failure to prove appears in this case in the form of
non-termination of the computing process that performs the
verification, despite allocating a reasonable amount of time and
memory resources.
This represents a strong indication of unconditional non-termination,
which is not surprising because, according to  Turing's work on
decision problems~\cite{Turing:On-Computable-Numbers-1937,Copeland:The-Essential-Turing-2004}, %Entscheidungsproblem
checking whether a first-order formula is a consequence
of a specification is well known to be undecidable.   
Therefore, even in the absence of the insight that we have gained from
previous experiments, we can interpret this result as an indication
that the remaining statements are not true.
We can establish this by proving their negations, which can be
done by running the following \Hlang\ verification code:
\begin{modalspec}
spec Q-ML-CK' =
  Q-ML
then %implies
  . @ s1 : not holds
  . @ s2 : not holds
  . @ s3 : not holds
  . @ s4 : not holds
  . @ s5 : holds
  . @ s6 : not holds
end
\end{modalspec}

All these properties can be checked successfully using either Vampire,
SPASS, or E, thus confirming what we have learned thus far about the
solution to our quiz.
Still (recalling an issue raised in
\Cref{subsection:formal-proofs-by-rewriting}), here it is once more
worth noting that, in general, this situation is not to be expected.
That is, given an arbitrary specification \texttt{SP} and a sentence
\(\rho\), we may have both $\texttt{SP} \not\models \rho$ and
$\texttt{SP} \not\models \neg \rho$.  However, if the specification
$\texttt{SP}$ is categorical (i.e., it has only one model) then
$\texttt{SP} \models \neg\rho$ and $\texttt{SP} \not\models \rho$ are
equivalent (try to show this, it is really easy!).
That is precisely our situation since, as we have already discussed in
\Cref{subsection:formal-specification-in-HPL}, the modal-logic
specification \texttt{Q-ML} is categorical.

% switching from one property to
% its negation within a proof obligation like we did above is not
% guaranteed to yield better results. 
% That is because, for arbitrary modal specifications \texttt{SP},
% nominals \(n\), and formul\ae\ \(\rho\), the entailments \(\texttt{SP}
% \models @{n}\colon \rho\) and \(\texttt{SP} \models @{n}\colon \lnot
% \rho\) may not be contrary one to the other. 
% Therefore, when viewed as proof tasks, both may terminate inconclusively.
% The reason we can use this technique successfully to fully solve our
% problem is that specification \texttt{Q-ML} is \emph{categorical}
% (i.e., as we established, all of its models are isomorphic), which
% implies that, for any nominal \(n\) and formula \(\rho\),
% \(\texttt{Q-ML} \models @{n}\colon \lnot \rho\) if and only if
% \(\texttt{Q-ML} \not\models @{n}\colon \rho\).

\subsection{Solving the problem `by hand'}

We have presented a computer-based solution to the modal logic ($\HPL$)
formalisation of our benchmark quiz.
This kind of approach works also in larger or much larger situations.
But our current problem is rather small in size, and so it happens that
it could be solved as well using `pencil on paper'.
One way to do it is by following a similar line of reasoning as in
\Cref{section:models-by-hand}. 
There are only two options for defining the assignment at \(s_{4}\):
either \(\correct \mapsto 0\) or \(\correct \mapsto
1\). 
For each of them, all the other assignments are uniquely determined in
a straightforward manner based on the satisfaction written for
\(s_{1}\), \(s_{2}\), \(s_{3}\), \(s_{5}\), and \(s_{6}\). 
This leads to two Kripke models where \correct\ evaluates
to \(0\) at all possible worlds except \(s_{4}\) and \(s_{5}\) --
where the values assigned to \correct\ are complementary. 
But only one of those Kripke models, given by \(\correct
\mapsto 0\) at \(s_{4}\), meets the requirements of the satisfaction
at \(s_{4}\).

\section{Conclusions}
\label{section:conclusions}

In this paper, we have considered a logical puzzle formulated in natural
language, and we have developed several ways to formalise it in mathematical
logical systems and, on this basis, to model it computationally.
We have then used the computational models that we obtained to solve
the puzzle.
\begin{enumerate}

\item Our first formalisation was in $\PL$.
  For that, we provided both a semantic computational modeling (based on
  equational logic and preorder algebra) and a proof-theoretic one
  (based on Hsiang's decision procedure for $\PL$). 

\item Our second formalisation was in $\HPL$, a modal logic.
  The computational solution relied on a logic-by-translation
  method that links modal logic with first-order logic and with
  tools/provers that have been developed for it.

\end{enumerate}
So, all in all, we have considered three approaches, two for $\PL$ and
one for $\HPL$; one is model theoretic, for $\PL$, while the other
two are proof theoretic.
If we compare these approaches in retrospective, then we can draw some
conclusions:
\begin{itemize}

\item The first two approaches require more effort to be put in the
  representation and specification of the problem, while the latter
  requires more expertise and additional intellectual effort for
  coping with a more expressive logic.

\item All three approaches involve sophisticated computational techniques.

\item The model-theoretic approach is the most straightforward way to
  solve the puzzle.
  It is also the most explicit, demanding additional input from us, as
  we need to encode, besides the puzzle itself, $\PL$ models and the
  satisfaction of the six constraints of the problem.
  But this method also gives the best results: it is guaranteed to
  terminate and provides a full picture of the solution to the puzzle.
  That is possible because, in $\PL$, finite signatures have a finite
  number of models, and each of those models is also finite, which is
  no longer the case for more expressive logics such as $\HPL$.

\item In the second approach, we have used a proof-theoretic decision
  procedure for $\PL$, thus bypassing the need to encode models.
  By doing so, we have retained in full the termination guarantees of
  the first approach while loosing some of its precision: if the
  procedure is successful, then we know that the property that is
  being checked holds true; otherwise, we infer that it does not hold,
  but we do not automatically get a counterexample.

\item The third approach uses a more expressive logic that greatly
  simplifies the encoding of the puzzle.
  Here, the specification part is reduced to a minimum, while the
  verification part is the most convoluted.
  Once the properties that we aim for are written, all we need to do
  is run some readily available theorem provers and wait for a result.
  At a glance, this seems highly convenient; however, as we noted, it
  comes at the cost of potential non-termination, meaning that for
  some properties we might not obtain a result, no matter how long we
  wait (and this aspect can vary depending on the prover used).
  Therefore, we gain ease of specification, but we loose some
  control over the way in which the puzzle is being solved.
  
\end{itemize}

\subsubsection*{Acknowledgments}
We thank Tashi Diaconescu for reading preliminary drafts of this work
and formulating some useful comments and suggestions for improving the
presentation. 

\bibliographystyle{asl}
\bibliography{CSNLR.bib,/users/diacon/TEX/tex.bib}

\end{document}